\documentclass[11pt]{article}

\usepackage{authblk}

\usepackage[margin=1.1in]{geometry}
\usepackage{amsmath,amssymb,amsthm}
\usepackage[colorlinks=true,linkcolor=blue,citecolor=blue]{hyperref}

\newtheorem{lemma}{Lemma}
\newtheorem{corollary}{Corollary}
\newtheorem{definition}{Definition}
\newtheorem{remark}{Remark}
\newtheorem{proposition}{Proposition}
\newtheorem{theorem}{Theorem}

\newcommand{\OPT}{\mathrm{OPT}}
\newcommand{\cost}{\mathrm{cost}}
\newcommand{\PoS}{\mathrm{PoS}}
\newcommand{\supp}{\mathrm{supp}}
\DeclareMathOperator*{\E}{\mathbb{E}}
\newcommand{\Prb}{\mathbb{P}}

\newcommand{\LE}{\operatorname{LE}}
\newcommand{\Marks}{\mathcal{M}}
\newcommand{\Dum}{\mathcal{D}}
\newcommand{\Blocks}{\mathcal{B}}
\DeclareMathOperator{\occ}{occ}
\DeclareMathOperator{\spn}{span}
\DeclareMathOperator{\scut}{sc}
\newcommand{\eu}{\mathrm{e}}

\title{Random Group Rerouting in Network-Design Games}
\author{Akaki Mamageishvili}
\affil{Offchain Labs}
\date{}

\begin{document}
\maketitle

\begin{abstract}
We prove two upper bounds on the price of stability of undirected Shapley network-design games with $n$ players. First, for \emph{multicast} games, in which all players share a common sink, the price of stability is $O(\log\log n)$, improving the long standing $O(\log n/\log\log n)$ bound of~\cite{Li2009}. Second, for the \emph{unrestricted} undirected game with arbitrary terminal pairs, the price of stability is $O\bigl((\log\log n)^2\bigr)$. This is the first $o(\log n)$ upper bound for the unrestricted undirected game. Both proofs use a common technique of \emph{group rerouting}: the cost of a global potential minimizer is bounded by comparing it against a polynomial-size family of simultaneous reroutings, in each of which an entire group of players is moved together through an optimal solution while the remaining players keep their original paths in place and let the movers use their paths.
\end{abstract}

\section{Introduction}\label{sec:intro}

Network design games provide a model of decentralized network formation. Each of $n$ players chooses a path connecting prescribed terminals in an undirected graph with nonnegative edge costs. The cost of every used edge is divided equally among its users, i.e., we have fair cost sharing. The social cost of a profile is defined as the total cost of its used edges. These games admit Rosenthal's exact potential function~\cite{rosenthal}, and hence always have pure Nash equilibria. The~\emph{price of stability} ($\PoS$) is the worst-case ratio between the cost of the cheapest Nash equilibrium and the optimum social cost.

~\cite{AnshelevichEtAl2008} introduced this model and proved the general upper bound $H_n=O(\log n)$, where $H_n:=\sum_{j=1}^n\frac1j$ is the $n$-th harmonic number. For general undirected games, the bound was subsequently improved by~\cite{disseretal} and by~\cite{mamageishvilietal}; the strongest currently known upper bound for arbitrary terminal pairs is $H_{n/2}+o(1)$~\cite{mamageishvilietal}, while the best known lower bound remains the constant $348/155$~\cite{lower_bounds}.

In a \emph{multicast} game, all players have a common sink node $t$ and potentially distinct source nodes. This common sink imposes a rooted, tree structure on both social optimal and equilibria profiles that is absent for arbitrary terminal pairs.~\cite{Li2009} used this structure to prove an $O(\log n/\log\log n)$ upper bound.~\cite{constant_multicast_special} shows a constant upper bound for multicast games in which sources form a quasi bipartite graph structure: for any two neighboring vertices in the graph, at least one of them corresponds to a source (or a sink) vertex of some player.

For the special case of broadcast games, in which every non-sink vertex is a source for some player, there was a series of improvements, culminating into a constant price of stability~\cite{loglogn,logloglogn,broadcast_constant}. For general multicast and unrestricted games, however, the asymptotic gaps remained open.

We prove the following two upper bounds. Both are exponential improvements over the bounds of~\cite{Li2009} and~\cite{mamageishvilietal} cited above. In the statements, $\cost(\mathcal N)$ denotes the social cost of a profile $\mathcal N$, $\OPT$ the optimum social cost, and $\log$ the natural logarithm; the formal definitions are given in Section~\ref{sec:mc-model}.

\begin{theorem}[Multicast games]\label{thm:main-multicast}
In every undirected multicast Shapley network-design game with $n$ players, every global minimizer $\mathcal N$ of Rosenthal's potential satisfies
\[
\cost(\mathcal N)\le(2\log H_n+13)\,\OPT .
\]
Consequently, the price of stability of undirected multicast Shapley network-design games with $n$ players is $O(\log\log n)$.
\end{theorem}

\begin{theorem}[General undirected games]\label{thm:main-general}
In every undirected Shapley network-design game with $n$ players and arbitrary terminal pairs, every global minimizer $\mathcal N$ of Rosenthal's potential satisfies
\[
\cost(\mathcal N)\le\Bigl(\frac{11\eu}{\log 2}+o(1)\Bigr)(\log\log n)^2\,\OPT ,
\]
where $\eu$ denotes Euler's number and the term $o(1)$ depends only on $n$ and tends to $0$ as $n\to\infty$. Consequently, the price of stability of undirected Shapley network-design games with $n$ players is $O\bigl((\log\log n)^2\bigr)$.
\end{theorem}

Theorem~\ref{thm:main-general} is the first $o(\log n)$ upper bound for the unrestricted undirected game.

\paragraph{A common technique: group rerouting.}
Both proofs upper-bound the social cost of a \emph{global minimizer} of Rosenthal's potential function by comparing it with a family of comparison profiles, in each of which a whole \emph{group} of players is rerouted simultaneously through an optimal solution, while the players outside the group stay on their equilibrium paths, which the movers then use. The players that stay are called \emph{routers} in Part~I and \emph{carriers} in Part~II. Because the potential is globally minimized, every comparison profile yields one inequality, and the inequalities are summed. 

\paragraph{Proof outline for Theorem~\ref{thm:main-multicast} (Part~I).}
The proof is based on  simultaneous block reroutings, where all players in the block go through a designated uniform random player, called router. The proof is elementary. Randomization only serves the purpose of simplifying the averaging argument: only the uniform draw of each single router is used (Remark~\ref{rem:marginals}). 

\paragraph{Proof outline for Theorem~\ref{thm:main-general} (Part~II).}
Fix a global potential minimizer $\mathcal N$ and an optimal profile $\mathcal O$ whose support is a forest. Color the players independently and uniformly with $q$ colors. For one color $r$, the color-$r$ players remain on their paths in $\mathcal N$ and act as \emph{carriers}; every other player moves. Inside each component of the optimal forest, a carrier $\zeta$ is represented by one labeled atomic teleport joining $s_\zeta$ to $t_\zeta$. A path in the tree-plus-teleports multigraph expands unambiguously into a chain of complete equilibrium paths joined by optimal-tree connectors. 
The transport theorem proves that one coloring simultaneously supports all colors and all optimal components with connector congestion $O(q\log^2 n)$ on every optimal-tree edge and at most $O(q\log n)$ movers on every carrier.
Its proof combines a Chernoff bound over enumeration of tree cuts, the logarithmic flow-cut gap for undirected multicommodity flow \cite{Aumann_Rabani}, and independent path rounding \cite{raghavan_thompson}. There are only $q$ global comparison profiles, one for each color. This joint construction is essential: every equilibrium-path user is a carrier in exactly one comparison, so the total number of adopted copies placed on an equilibrium edge is at most $O(q\log n)$ times its original load, regardless of how many optimal components its users belong to. Harmonic concavity converts this multiplicative overload into an $O(\log\log n)$ potential loss per unit of cost on high-load edges, while low-load edges provide positive credit. The result is a weighted threshold inequality, with one damage term for the edges above the threshold. Applying it at squared thresholds and bounding the high-load cost recursively gives Theorem~\ref{thm:main-general}: the damage coefficient halves from one band to the next, so the damages do not compound, and only the lowest band pays the full factor $\log\log n$. The use of several potential-comparison profiles and of optimal-forest connectors follows the line of work of~\cite{mamageishvilietal}; the new ingredients here are multi-hop adoption through atomic carrier paths, the random-color transport theorem, and the joint cross-component accounting.

\paragraph{Organization.}
Section~\ref{sec:mc-model} introduces the model and the notation, and proves two preliminary lemmas that are used in both parts: the harmonic estimates (Lemma~\ref{lem:gen-harmonic}) and the forest structure of the optimal profile (Lemma~\ref{lem:gen-forest}). Part~I (Sections \ref{sec:blocks} and \ref{sec:potential}) proves Theorem~\ref{thm:main-multicast}; Part~II (Sections~\ref{sec:structural_forests}--\ref{sec:gen-main}) proves Theorem~\ref{thm:main-general}. Apart from their common dependence on Section~\ref{sec:mc-model}, the two parts are independent of each other. Section~\ref{sec:conclusion} concludes.

\section{Model and setup}\label{sec:mc-model}

Throughout, $\log$ denotes the natural logarithm, $\log_2$ the logarithm to base $2$, and $\eu$ Euler's number. For a positive integer $m$, let $[m]:=\{1,\dots,m\}$.

Let $(V,E)$ be a finite undirected graph with edge costs $c_e\ge 0$, $e\in E$. For a subgraph $T$ of $(V,E)$, with vertex set $V(T)$ and edge set $E(T)$, let $c(T):=\sum_{e\in E(T)}c_e$. For a walk $W$ in $(V,E)$ and an edge $e\in E$, we write $e\in W$ if $W$ traverses $e$. Player $i\in[n]$ has a source $s_i\in V$ and a sink $t_i\in V$, called her \emph{terminals}; her strategies are the simple paths from $s_i$ to $t_i$, generically denoted by $P_i$. Players with $s_i=t_i$ always use the empty path and are discarded. A \emph{profile} is a tuple $\sigma=(P_1,\dots,P_n)$ consisting of one strategy $P_i$ for every player $i$. For a profile $\sigma$ and an edge $e\in E$, the \emph{load}
$$f_e(\sigma):=\bigl|\{i\in[n]:e\in P_i\}\bigr|$$
is the number of players using $e$; each of these players pays $c_e/f_e(\sigma)$ on that edge. The \emph{support} $\supp(\sigma)$ of $\sigma$ is the subgraph of $(V,E)$ formed by the edges $e$ with $f_e(\sigma)>0$ and their endpoints, and the \emph{social cost} of $\sigma$ is
$$\cost(\sigma):=\sum_{e:\,f_e(\sigma)>0}c_e=c\bigl(\supp(\sigma)\bigr).$$
Let
$$H_m:=\sum_{j=1}^m\frac1j\quad(m\ge1),\qquad H_0:=0 .$$

Rosenthal's potential function~\cite{rosenthal} is defined as
$$\Phi(\sigma):=\sum_{e\in E}c_eH_{f_e(\sigma)} .$$

Since the game is finite, a global minimizer of $\Phi$ exists, and since the potential is exact, every global minimizer is a pure Nash equilibrium~\cite{rosenthal}. Fix an arbitrary global minimizer
$$\mathcal N=(N_1,\dots,N_n)$$
of $\Phi$, and let
$$E(\mathcal N):=\{e\in E:f_e(\mathcal N)>0\},\qquad U(e):=\{i\in[n]:e\in N_i\}\quad(e\in E).$$
We call $N_i$ the \emph{equilibrium path} of player $i$ and the edges in $E(\mathcal N)$ the \emph{equilibrium edges}. The symbol $f_e$ without an argument is an abbreviation whose meaning is fixed separately in each part: in Part~I, $f_e:=f_e(\sigma)$ for a profile $\sigma$ specified there, and in Part~II, $f_e:=f_e(\mathcal N)$.

Let $\mathcal O=(O_1,\dots,O_n)$ be a socially optimal profile, i.e., a profile of minimum social cost, whose support has the minimum number of edges among all socially optimal profiles. Let $\OPT:=\cost(\mathcal O)$.

Comparing the global potential minimizer with the optimal profile gives

\begin{equation}\label{eq:gen-potopt}
\Phi(\mathcal N)\le\Phi(\mathcal O)\le H_n\,\OPT .
\end{equation}

\paragraph{Loop erasure.}
For a walk $W=(v_0,v_1,\dots,v_\ell)$ in $(V,E)$ define $\LE(W)$ as follows: if all $v_j$ are distinct, $\LE(W):=W$; otherwise let $(p,p')$ be the lexicographically smallest pair with $p<p'$ and $v_p=v_{p'}$, delete $v_{p+1},\dots,v_{p'}$ from $W$, and repeat. The procedure terminates, and $\LE(W)$ is a simple path from $v_0$ to $v_\ell$ whose edge set is contained in the edge set $\{\{v_{j-1},v_j\}:1\le j\le\ell\}$ of $W$.

\subsection{Harmonic estimates}\label{sec:harmonic}

We shall use the following elementary harmonic estimates.

\begin{lemma}\label{lem:gen-harmonic}
For nonnegative integers in the indicated ranges:

\begin{align}
\log(m+1)&\le H_m\le 1+\log m&&(m\ge1),\label{eq:gen-Hint}\\
H_{x+y}&\le H_x+H_y&&(x,y\ge0),\label{eq:subadd}\\
H_z-H_f&\le\frac{z-f}{f+1}&&(z,f\ge0),\label{eq:tangent}\\
H_y-H_x&\le\log\frac yx&&(1\le x\le y).\label{eq:logbound}
\end{align}
Moreover, the sequence $(H_m/m)_{m\ge1}$ is nonincreasing.
\end{lemma}

\begin{proof}
\eqref{eq:gen-Hint}: comparing the sum $H_m=\sum_{j=1}^m\frac1j$ with integrals of the decreasing function $t\mapsto\frac1t$ gives
\[
\log(m+1)=\int_1^{m+1}\frac{dt}{t}\le H_m\le1+\int_1^m\frac{dt}{t}=1+\log m .
\]

\eqref{eq:subadd}: $H_{x+y}-H_x=\sum_{j=1}^y\frac1{x+j}\le\sum_{j=1}^y\frac1j=H_y$.

\eqref{eq:tangent}: if $z\ge f$, then $H_z-H_f=\sum_{j=f+1}^z\frac1j\le\frac{z-f}{f+1}$, each of the $z-f$ summands being at most $\frac1{f+1}$. If $z<f$ (so $f\ge1$), then $H_f-H_z=\sum_{j=z+1}^f\frac1j\ge\frac{f-z}{f}\ge\frac{f-z}{f+1}$, each of the $f-z$ summands being at least $\frac1f$; multiplying by $-1$ gives $H_z-H_f\le\frac{z-f}{f+1}$.

\eqref{eq:logbound}: $H_y-H_x=\sum_{j=x+1}^y\frac1j\le\sum_{j=x+1}^y\int_{j-1}^{j}\frac{dt}{t}=\log\frac yx$, since $\frac1j\le\frac1t$ for $t\in[j-1,j]$.

Monotonicity: $\frac{H_{m+1}}{m+1}\le\frac{H_m}{m}$ is equivalent to $m\bigl(H_m+\frac1{m+1}\bigr)\le(m+1)H_m$, i.e.\ to $\frac{m}{m+1}\le H_m$, which holds because $H_m\ge1$ for $m\ge1$.
\end{proof}

\subsection{The optimal forest}\label{sec:forest}

\begin{lemma}\label{lem:gen-forest}
The support of $\mathcal O$ is a forest.
\end{lemma}

\begin{proof}
Suppose that the support of $\mathcal O$ contains a cycle $C$, and choose an edge $e=uv$ of $C$. Leave unchanged every path not using $e$. In every path using $e$, replace its traversal of $e$ by the complementary $u$--$v$ path $C-e$, traversed in the corresponding direction, and apply the loop erasure $\LE$ to the resulting walk. The resulting profile uses no edge outside the old support and does not use $e$, so its social cost is at most $\OPT$; since no profile costs less than $\OPT$, optimality forces its cost to equal $\OPT$. But its support has fewer edges, contradicting the choice of $\mathcal O$.
\end{proof}

\part{Multicast Games}\label{part:multicast}

\section{The tour, the marks, and the blocks}\label{sec:blocks}

\paragraph{The tour.}
Throughout Part~I, the game is a multicast game with common sink $t$, that is, $t_i=t$ for every player $i$. Every path $O_i$ ends at $t$, so $\supp(\mathcal O)$ is connected, and by Lemma~\ref{lem:gen-forest} it is a tree, which we denote by $T^*$. It contains $t$ and every source $s_i$, and $c(T^*)=\OPT$. Let $\nu:=|E(T^*)|$. Fix a closed walk
\[
w=(w_0,w_1,\dots,w_{2\nu}),\qquad w_0=w_{2\nu}=t,
\]
in $T^*$ that traverses every edge of $T^*$ exactly twice (for instance, the vertex sequence visited by a depth-first traversal of $T^*$ started at $t$). The integers $0,1,\dots,2\nu$ are the \emph{positions} of the tour; the integers $k\in\{1,\dots,2\nu\}$ are its \emph{edge occurrences}, occurrence $k$ being the traversal of the edge
$$e(k):=\{w_{k-1},w_k\}\in E(T^*),\qquad\text{with cost }c(k):=c_{e(k)}.$$

Every edge of $T^*$ is $e(k)$ for exactly two occurrences $k$, hence
\begin{equation}\label{eq:tourcost}
\sum_{k=1}^{2\nu}c(k)=2\,\OPT .
\end{equation}
For positions $p,p'$ the \emph{tour segment} $S(p,p')$ is the walk
\[
S(p,p'):=\begin{cases}(w_p,w_{p+1},\dots,w_{p'}),&p\le p',\\ (w_p,w_{p-1},\dots,w_{p'}),&p>p'.\end{cases}
\]
It is a walk in $T^*$ from $w_p$ to $w_{p'}$, and its set of edge occurrences is

\[
\occ(p,p'):=\{k:\min(p,p')<k\le\max(p,p')\}.
\]

\paragraph{Marks.}
For every player $i$ fix a position $\pi(i)$ with $w_{\pi(i)}=s_i$; such a position exists because $s_i\in V(T^*)$. Fix an integer $b\ge1$, the \emph{block size}, and let $d=d(b)\in\{0,1,\dots,b-1\}$ be the unique integer so that $b\mid (n+d)$. Let $\Dum_b:=\{\delta_1,\dots,\delta_d\}$ be a set of $d$ formal \emph{dummy marks}, all with position $\pi(\delta_j):=2\nu$, the final occurrence of $t$. The \emph{mark set} is
\[
\Marks_b:=[n]\cup\Dum_b,\qquad|\Marks_b|=n+d .
\]
Order $\Marks_b$ linearly by $\mu\prec\mu'$ if $\pi(\mu)<\pi(\mu')$, or $\pi(\mu)=\pi(\mu')$ and $\iota(\mu)<\iota(\mu')$, where $\iota(i):=i$ for players and $\iota(\delta_j):=n+j$. Thus $\prec$ orders the marks by position, breaking ties by index.

\paragraph{Blocks.}
Enumerate $\Marks_b$ in $\prec$-order as $\mu_1\prec\mu_2\prec\dots\prec\mu_{n+d}$, and for $\kappa=1,\dots,n_b:=(n+d)/b$ define the \emph{block}
\[
B_\kappa:=\{\mu_{(\kappa-1)b+1},\mu_{(\kappa-1)b+2},\dots,\mu_{\kappa b}\},
\]
so that $\Blocks_b:=\{B_1,\dots,B_{n_b}\}$ partitions $\Marks_b$ into $n_b$ sets of exactly $b$ marks, and every mark of $B_\kappa$ precedes every mark of $B_{\kappa'}$ whenever $\kappa<\kappa'$. For a block $B$ let

$$r_B:=|B\cap[n]|\le b$$

for its number of players. Every player lies in exactly one block, denoted $B(i)$, and $\sum_Br_B=n$. Because $d<b$, only the last block $B_{n_b}$ can contain dummy marks.

\paragraph{Router choices.}
A \emph{router choice} is a map $\omega$ that assigns to every block $B\in\Blocks_b$ a mark $\omega_B\in B$, its \emph{router}. Let $\Omega_b$ be the set of all router choices, $|\Omega_b|=b^{n_b}$, and let $\Prb$ be the uniform probability measure on $\Omega_b$. Under $\Prb$, every router $\omega_B$, $B\in\Blocks_b$, is uniformly distributed on its block; this is the only property of $\Prb$ that is used below (Remark~\ref{rem:marginals}).

\paragraph{The comparison profile.}
Fix a profile $\sigma=(P_1,\dots,P_n)$, called the \emph{current profile}, and a router choice $\omega$. For a player $i$ with block $B=B(i)$ and router $j=\omega_B$ define the walk
\[
W_i(\omega):=
\begin{cases}
P_i,&\text{if }j=i,\\[2pt]
S\bigl(\pi(i),\pi(j)\bigr)\circ P_j,&\text{if }j\in[n]\setminus\{i\},\\[2pt]
S\bigl(\pi(i),2\nu\bigr),&\text{if }j\in\Dum_b,
\end{cases}
\]
where $\circ$ denotes concatenation of walks. In the second case $S(\pi(i),\pi(j))$ is a walk from $w_{\pi(i)}=s_i$ to $w_{\pi(j)}=s_j$ and $P_j$ starts at $s_j$; in the third case $S(\pi(i),2\nu)$ ends at $w_{2\nu}=t$. In every case $W_i(\omega)$ is a walk from $s_i$ to $t$. The \emph{comparison profile} is
\[
\sigma'(\omega):=\bigl(\LE(W_1(\omega)),\dots,\LE(W_n(\omega))\bigr),
\]
a profile of the game. We call $S(\pi(i),\pi(\omega_{B(i)}))$ the \emph{connector} of $i$ and $P_{\omega_{B(i)}}$ her \emph{continuation}; a router has no connector and keeps her current path.

\begin{definition}\label{def:stable}
A profile $\sigma$ is \emph{$b$-block-stable} (with respect to the fixed tour, marks and loop-erasure rule) if $\Phi(\sigma)\le\Phi(\sigma'(\omega))$ for every router choice $\omega\in\Omega_b$.
\end{definition}
Every global minimizer of $\Phi$ is $b$-block-stable for every $b\ge1$, because $\sigma'(\omega)$ is a profile.

\paragraph{The three counting quantities.}
For the current profile $\sigma$ let $f_e:=f_e(\sigma)$, and for a block $B$ and an edge $e$ let
\[
u_{e,B}:=|\{i\in B\cap[n]:e\in P_i\}|,\qquad\text{so that}\qquad\sum_{B\in\Blocks_b}u_{e,B}=f_e .
\]
For a router choice $\omega$ define
\begin{align}
Z_e(\omega)&:=\sum_{B\in\Blocks_b}r_B\cdot\mathbf 1\bigl[\omega_B\in[n]\text{ and }e\in P_{\omega_B}\bigr],\label{eq:Z}\\
m_k(\omega)&:=\bigl|\{i\in[n]:\omega_{B(i)}\ne i\text{ and }k\in\occ(\pi(i),\pi(\omega_{B(i)}))\}\bigr|\quad(1\le k\le2\nu),\label{eq:m}\\
M_e(\omega)&:=\sum_{k:\,e(k)=e}m_k(\omega).\label{eq:M}
\end{align}
In words: $Z_e$ is the number of players whose continuation contains $e$, routers included, where a dummy router's block contributes nothing; $m_k$ is the number of connectors that traverse occurrence $k$; and $M_e$ is the number of connector traversals of the physical edge $e$, summed over its two occurrences (it is $0$ if $e\notin E(T^*)$).

Next, we prove two (deterministic) lemmas.

\begin{lemma}\label{lem:load}
For every router choice $\omega$ and every edge $e\in E$,
\[
f_e(\sigma'(\omega))\le Z_e(\omega)+M_e(\omega).
\]
\end{lemma}
\begin{proof}
Fix $\omega$ and $e$. Since the edge set of $\LE(W_i)$ is contained in that of $W_i$,
\[
f_e(\sigma')=|\{i:e\in\LE(W_i)\}|\le|\{i:e\in W_i\}| .
\]
Let $i$ be a player with $e\in W_i$, and let $B=B(i)$, $j=\omega_B$. By the definition of $W_i$, either $j\in[n]$ and $e\in P_j$, or $j\ne i$ and $e=e(k)$ for some occurrence $k\in\occ(\pi(i),\pi(j))$ of the connector of $i$. Players of the first kind are contained in $\bigcup\{B\cap[n]:\omega_B\in[n],\,e\in P_{\omega_B}\}$, a set of exactly $Z_e$ players. Every player of the second kind is counted in $m_k$ for some $k$ with $e(k)=e$, so there are at most $\sum_{k:e(k)=e}m_k=M_e$ of them.
\end{proof}

\begin{lemma}\label{lem:congestion}
For every router choice $\omega$ and every occurrence $k$, $m_k(\omega)\le b$.
\end{lemma}

\begin{proof}
For a block $B$ let $\underline\pi(B):=\min_{\mu\in B}\pi(\mu)$ and $\overline\pi(B):=\max_{\mu\in B}\pi(\mu)$, and let $\spn(B):=\{k:\underline\pi(B)<k\le\overline\pi(B)\}$ be the set of occurrences lying between the first and the last mark of $B$. If $\kappa<\kappa'$, every mark of $B_\kappa$ precedes every mark of $B_{\kappa'}$ in $\prec$, and $\prec$ is nondecreasing in position, so $\overline\pi(B_\kappa)\le\underline\pi(B_{\kappa'})$; hence $k\in \spn(B_\kappa)$ implies $k\le\overline\pi(B_\kappa)\le\underline\pi(B_{\kappa'})$ and $k\notin \spn(B_{\kappa'})$. The sets $\spn(B)$, $B\in\Blocks_b$, are therefore pairwise disjoint.

If a player $i$ is counted in $m_k$, then both $\pi(i)$ and $\pi(\omega_{B(i)})$ lie in the interval $[\underline\pi(B(i)),\overline\pi(B(i))]$, so
\[
\occ\bigl(\pi(i),\pi(\omega_{B(i)})\bigr)\subseteq \spn(B(i)),\qquad\text{and in particular }k\in \spn(B(i)).
\] Consequently all players counted in $m_k$ belong to the single block $B$ with $k\in \spn(B)$ (if there is none, $m_k=0$), and they are players of $B$ other than its router; thus $m_k\le r_B\le b$.
\end{proof}

\section{The potential comparison}\label{sec:potential}

\begin{lemma}\label{lem:comparison}
Let $\sigma$ be $b$-block-stable. Then
\begin{equation}\label{eq:comparison}
\sum_{e:\,f_e\ge1}c_e\bigl(H_{f_e}-\E H_{Z_e}\bigr)\le2H_b\,\OPT ,
\end{equation}
and for every edge $e$ with $f_e\ge1$,

\begin{equation}\label{eq:two-bounds}
\E H_{Z_e}\le H_{f_e}
\qquad\text{and}\qquad
\E H_{Z_e}\le\frac{f_e}{b}H_b ,
\end{equation}

where $\E$ denotes expectation with respect to the uniform router choice.
\end{lemma}
\begin{proof}
Fix a router choice $\omega$ and abbreviate $Z_e=Z_e(\omega)$, $m_k=m_k(\omega)$, $M_e=M_e(\omega)$. By Lemma~\ref{lem:load}, the monotonicity of $m\mapsto H_m$, applying~\eqref{eq:subadd} twice (once to split $Z_e+M_e$, once to split $M_e=\sum_{k:e(k)=e}m_k$), we obtain: 

$$\Phi(\sigma'(\omega))\le\sum_{e\in E}c_eH_{Z_e+M_e}
\le\sum_{e\in E}c_eH_{Z_e}+\sum_{e\in E}c_e\sum_{k:\,e(k)=e}H_{m_k}
=\sum_{e\in E}c_eH_{Z_e}+\sum_{k=1}^{2\nu}c(k)H_{m_k}.$$

By Lemma~\ref{lem:congestion} and \eqref{eq:tourcost}, the last sum is at most $H_b\sum_kc(k)=2H_b\OPT$. Block stability gives $\Phi(\sigma)\le\Phi(\sigma'(\omega))$, so
\[
\sum_{e\in E}c_eH_{f_e}\le\sum_{e\in E}c_eH_{Z_e(\omega)}+2H_b\OPT\qquad\text{for every }\omega .
\]
Averaging over $\omega$ gives \eqref{eq:comparison}, once we note that an edge with $f_e=0$ lies on no current path, so $Z_e(\omega)=0$ for every $\omega$ and the edge contributes $0$ to both sides.

For proving~\eqref{eq:two-bounds}, fix $e$ with $f_e\ge1$. For a block $B$, the event $\{\omega_B\in[n],\,e\in P_{\omega_B}\}$ occurs for exactly $u_{e,B}$ of the $b$ equally likely routers of $B$, so it has probability $u_{e,B}/b$. Hence, using $r_B\le b$,
\[
\E Z_e=\sum_{B}r_B\frac{u_{e,B}}{b}\le\sum_Bu_{e,B}=f_e .
\]
Applying \eqref{eq:tangent} with $z=Z_e(\omega)$ and $f=f_e$ for each $\omega$ and averaging,
\[
\E H_{Z_e}\le H_{f_e}+\frac{\E Z_e-f_e}{f_e+1}\le H_{f_e},
\]
which is the first bound. For the second, \eqref{eq:subadd} applied to the sum \eqref{eq:Z} gives, for every $\omega$,
\[
H_{Z_e(\omega)}\le\sum_BH_{r_B}\cdot\mathbf 1\bigl[\omega_B\in[n],\,e\in P_{\omega_B}\bigr],
\]
and taking expectations, then using $H_{r_B}\le H_b$,

\[
\E H_{Z_e}\le\sum_B\frac{u_{e,B}}{b}H_{r_B}\le\frac{H_b}{b}\sum_Bu_{e,B}=\frac{f_e}{b}H_b .
\]
\end{proof}

For a profile $\sigma$ and an integer $G$ with $1\le G\le n$ define
\[
F_G(\sigma):=\sum_{e:\,1\le f_e(\sigma)\le G}c_eH_{f_e(\sigma)},
\qquad
\alpha_{G,b}:=\frac{G\,H_b}{b\,H_G}.
\]

\begin{proposition}\label{prop:threshold}
If $\sigma$ is $b$-block-stable and $\alpha_{G,b}<1$, then
\begin{equation}\label{eq:threshold}
F_G(\sigma)\le\frac{2H_b}{1-\alpha_{G,b}}\,\OPT .
\end{equation}
\end{proposition}
\begin{proof}
Let $e$ be an edge with $1\le f_e\le G$. Since $(H_m/m)_{m\ge1}$ is nonincreasing (Lemma~\ref{lem:gen-harmonic}), $f_e/H_{f_e}\le G/H_G$, and the second bound in \eqref{eq:two-bounds} gives
\[
\E H_{Z_e}\le\frac{f_eH_b}{b}=\frac{f_eH_b}{bH_{f_e}}H_{f_e}\le\alpha_{G,b}H_{f_e},
\qquad\text{hence}\qquad
H_{f_e}-\E H_{Z_e}\ge(1-\alpha_{G,b})H_{f_e}.
\]
For an edge with $f_e>G$, the first bound in \eqref{eq:two-bounds} gives $H_{f_e}-\E H_{Z_e}\ge0$. Inserting both into \eqref{eq:comparison},
\[
(1-\alpha_{G,b})F_G(\sigma)\le\sum_{e:\,f_e\ge1}c_e\bigl(H_{f_e}-\E H_{Z_e}\bigr)\le2H_b\OPT .\qedhere
\]
\end{proof}

\begin{corollary}\label{cor:sharp}
Let $b_G:=\lceil16GH_G\rceil$. If $\sigma$ is $b_G$-block-stable, then
\begin{equation}\label{eq:sharp}
F_G(\sigma)\le\bigl(2H_G+2\log H_G+9\bigr)\OPT .
\end{equation}
\end{corollary}
\begin{proof}
Let $h:=H_G\ge1$ and $\beta:=h+\log(17h)$. Since $Gh\ge1$, we have $16Gh\le b_G\le16Gh+1\le17Gh$. By \eqref{eq:logbound} with $x=G$, $y=b_G$,

\[
H_{b_G}\le H_G+\log\frac{b_G}{G}\le h+\log(17h)=\beta,
\qquad
\alpha_{G,b_G}=\frac{GH_{b_G}}{b_GH_G}\le\frac{G\beta}{16Gh\cdot h}=\frac{\beta}{16h^2}.
\]

The function $h\mapsto3h-\log(17h)$ is positive at $h=1$ (as $\log17<3$) and has derivative $3-\frac1h>0$ for $h\ge1$, so $\log(17h)<3h$, whence $\beta<4h$ and $\alpha_{G,b_G}<\frac{4h}{16h^2}\le\frac14$. The right-hand side of \eqref{eq:threshold} is increasing in $H_b$ for fixed $b$, $G$, so replacing $H_{b_G}$ by $\beta$ and $\alpha_{G,b_G}$ by $\beta/(16h^2)$ can only increase it:
\[
\frac{F_G(\sigma)}{\OPT}\le\frac{2\beta}{1-\beta/(16h^2)}=2\beta+\frac{2\beta^2}{16h^2-\beta}
\le2h+2\log h+2\log17+\frac{32h^2}{16h^2-4h},
\]
using $\beta<4h$ in the numerator and denominator of the last fraction. Finally, $2\log17<6$, and $\frac{32h^2}{16h^2-4h}=\frac{8h}{4h-1}$ is decreasing in $h$ with value $\frac83$ at $h=1$, so the bound is less than $2h+2\log h+9$.
\end{proof}

All components are in place to prove Theorem~\ref{thm:main-multicast}.

\begin{proof}[Proof of Theorem~\ref{thm:main-multicast}]
Let $\mathcal N$ be the global minimizer of $\Phi$ fixed in Section~\ref{sec:mc-model}; it is $b$-block-stable for every $b$, in particular for $b=b_G$, $1\le G\le n$. We apply the results of this section to the current profile $\sigma:=\mathcal N$, so that $f_e=f_e(\mathcal N)$. Let $h_G:=H_G$, and for $1\le f\le n$

\[
a_f:=H_f\sum_{e:\,f_e=f}c_e,\qquad F_G:=\sum_{f=1}^Ga_f=F_G(\mathcal N),\qquad F_0:=0 .
\]

Since every used edge has load in $\{1,\dots,n\}$,
\[
\cost(\mathcal N)=\sum_{f=1}^n\sum_{e:f_e=f}c_e=\sum_{f=1}^n\frac{a_f}{h_f}=\sum_{f=1}^n\frac{F_f-F_{f-1}}{h_f}
=\frac{F_n}{h_n}+\sum_{G=1}^{n-1}F_G\Bigl(\frac1{h_G}-\frac1{h_{G+1}}\Bigr),
\]
the last step by rearranging the sum (summation by parts). All coefficients of the $F_G$ are positive, so we may replace each $F_G$ by the upper bound \eqref{eq:sharp}, $F_G\le(2h_G+2\log h_G+9)\OPT$. We treat the two parts of this bound separately.

\emph{The part $2h_G$.} Its total contribution is
\begin{align*}
\Bigl[\frac{2h_n}{h_n}+\sum_{G=1}^{n-1}2h_G\Bigl(\frac1{h_G}-\frac1{h_{G+1}}\Bigr)\Bigr]\OPT
&=\Bigl[2+2\sum_{G=1}^{n-1}\frac{h_{G+1}-h_G}{h_{G+1}}\Bigr]\OPT\\
&\le\Bigl[2+2\int_{h_1}^{h_n}\frac{dx}{x}\Bigr]\OPT=(2+2\log h_n)\OPT,
\end{align*}
because $\frac1x\ge\frac1{h_{G+1}}$ for $x\in[h_G,h_{G+1}]$, so $\frac{h_{G+1}-h_G}{h_{G+1}}\le\int_{h_G}^{h_{G+1}}\frac{dx}{x}$, and $h_1=1$.

\emph{The part $2\log h_G+9$.} Since $\frac1{h_G}-\frac1{h_{G+1}}=\int_{h_G}^{h_{G+1}}\frac{dx}{x^2}$ and $x\mapsto2\log x+9$ is increasing,

\[
(2\log h_G+9)\Bigl(\frac1{h_G}-\frac1{h_{G+1}}\Bigr)\le\int_{h_G}^{h_{G+1}}\frac{2\log x+9}{x^2}\,dx .
\]
Summing over $G$ and adding the $F_n$-term, the total contribution is at most

\[
\Bigl[\frac{2\log h_n+9}{h_n}+\int_1^{h_n}\frac{2\log x+9}{x^2}\,dx\Bigr]\OPT
=\Bigl[\frac{2\log h_n+9}{h_n}+11-\frac{2\log h_n+11}{h_n}\Bigr]\OPT
=\Bigl(11-\frac2{h_n}\Bigr)\OPT,
\]
where we used that $-\frac{2\log x+11}{x}$ is an antiderivative of $\frac{2\log x+9}{x^2}$.

Adding the two parts,
\[
\cost(\mathcal N)\le\Bigl(2\log H_n+13-\frac2{H_n}\Bigr)\OPT\le(2\log H_n+13)\OPT .
\]
\end{proof}

\begin{remark}\label{rem:marginals}
The proof of Lemma~\ref{lem:comparison} uses the measure $\Prb$ only through the law of each single router: \eqref{eq:comparison} is an average of an inequality that holds for every router choice, and both bounds in \eqref{eq:two-bounds} follow by linearity of expectation from the fact that every router $\omega_B$ is uniformly distributed on its block $B$. The independence of the routers of different blocks is not used. Consequently, Lemma~\ref{lem:comparison}, Proposition~\ref{prop:threshold}, Corollary~\ref{cor:sharp} and the proof of Theorem~\ref{thm:main-multicast} remain valid if, in Definition~\ref{def:stable} and in the definition of $\E$, the set $\Omega_b$ is replaced by the set of the $b$ router choices $\omega^{(1)},\dots,\omega^{(b)}$, where $\omega^{(j)}$ assigns to every block its $j$-th mark in the order $\prec$. In this form, the proof of Theorem~\ref{thm:main-multicast} compares $\mathcal N$ with $\sum_{G=1}^{n}b_G=O(n^2\log n)$ comparison profiles.
\end{remark}

\part{General Games}\label{part:general}

\section{Structural Observations}
\label{sec:structural_forests}

Throughout Part~II, $f_e:=f_e(\mathcal N)$ for every edge $e\in E$. By Lemma~\ref{lem:gen-forest}, $\supp(\mathcal O)$ is a forest; its edges are called \emph{optimal-forest edges}. Let $\mathcal T$ be the set of the connected components of $\supp(\mathcal O)$; every $T\in\mathcal T$ is a tree, called an \emph{optimal component}. For $T\in\mathcal T$, let
\[
I(T):=\{i\in[n]:O_i\subseteq T\},\qquad m_T:=|I(T)| ,
\]
and call the vertices $s_i,t_i$ with $i\in I(T)$ the \emph{terminals} of $T$. The sets $I(T)$, $T\in\mathcal T$, partition $[n]$, and

\[
\sum_{T\in\mathcal T}c(T)=\OPT .
\]

For $T\in\mathcal T$, take the minimal subtree of $T$ containing the terminals of $T$, and suppress every nonterminal vertex of degree two, i.e., replace the two edges at such a vertex by a single edge joining its two neighbors, until no such vertex remains. Denote the resulting tree by $\widehat T$. Its vertex set contains all terminals of $T$, and each of its edges, called a \emph{reduced edge}, represents a path in $T$.

\begin{lemma}\label{lem:gen-reduction}
For every $T\in\mathcal T$,
$|E(\widehat T)|\le 4m_T-3<4m_T.$
Every routing in $\widehat T$ expands uniquely to one in $T$, and every original edge on the path represented by one reduced edge receives the same load as that reduced edge.
\end{lemma}

\begin{proof}
Let $Z_T$ be the set of the terminals of $T$. Then $|Z_T|\le2m_T$. In $\widehat T$, every leaf is a terminal and every nonterminal vertex has degree at least three. If $\ell$ is the number of leaves of $\widehat T$ and $y$ the number of its vertices of degree at least three, then
\[
\sum_{v\in V(\widehat T)}(\deg(v)-2)=-2
\]
implies $y\le\ell-2$. Therefore,

\[
|V(\widehat T)|\le|Z_T|+y\le2m_T+(2m_T-2)=4m_T-2,
\]
and $|E(\widehat T)|\le4m_T-3$.

Each reduced edge represents one maximal series path in $T$. Expanding an occurrence of the reduced edge traverses every edge of that series path, so the loads agree edge by edge.
\end{proof}

\section{Joint chained rerouting}\label{sec:gen-reroute}

\subsection{The joint chained-rerouting inequality}\label{sec:gen-inequality}

\begin{definition}\label{def:gen-chained}
A \emph{joint chained rerouting} consists of a mover set $W\subseteq[n]$ and, for every mover $i\in W$, whose terminals lie in the optimal component $T_i$ (that is, $i\in I(T_i)$), a prescribed walk from $s_i$ to $t_i$ of the form

\[
Q^{(i)}_0\circ A^{(i)}_1\circ Q^{(i)}_1\circ\cdots\circ
A^{(i)}_{h_i}\circ Q^{(i)}_{h_i},\qquad h_i\ge0,
\]
where $\circ$ denotes concatenation of walks, every $A^{(i)}_j$ is the entire equilibrium path $N_\zeta$ of a nonmoving player $\zeta\in I(T_i)\setminus W$, traversed in either direction, and every $Q^{(i)}_j$ is a (possibly empty) path in $T_i$, called a \emph{connector}. In the rerouted profile, the path of every mover $i\in W$ is the loop erasure $\LE$ of her prescribed walk, and every player outside $W$ retains her path in $\mathcal N$.
\end{definition}

For $e\in E(\mathcal N)$ and an optimal-forest edge $a$, define
\[
\ell_e:=\bigl|\{i\in W:e\in N_i\}\bigr|,\qquad
\delta_e:=\sum_{i\in W}\bigl|\{j:e\in A^{(i)}_j\}\bigr|,\qquad
M_a:=\Bigl|\Bigl\{i\in W:a\in\bigcup_jQ^{(i)}_j\Bigr\}\Bigr| .
\]

We establish a joint chained-rerouting inequality: 

\begin{lemma}\label{lem:gen-reroute}
Every joint chained rerouting satisfies
\begin{equation}\label{eq:gen-reroute}
\sum_{e\in E(\mathcal N)}c_e\bigl(H_{f_e}-H_{f_e-\ell_e+\delta_e}\bigr)
\le\sum_{T\in\mathcal T}\sum_{a\in E(T)}c_aH_{M_a} .
\end{equation}
\end{lemma}

\begin{proof}
Let $\sigma'$ be the profile obtained after the rerouting and loop erasure. Extend $f_g=\ell_g=\delta_g=0$ when $g\notin E(\mathcal N)$, and set $M_g=0$ when $g$ is not an optimal-forest edge.

The $f_g-\ell_g$ old users of $g$ that do not move retain their paths. Every occurrence of $g$ in an adopted carrier path is counted in $\delta_g$, and every mover whose connector union contains $g$ is counted in $M_g$. After loop erasure a mover uses $g$ at most once. Hence, even if the accounting counts one mover several times, it only overestimates the new load:

\[
f_g(\sigma')\le f_g-\ell_g+\delta_g+M_g .
\]

Let $z_g:=f_g-\ell_g+\delta_g\ge0$. Since $\mathcal N$ globally minimizes $\Phi$,

\[
0\le\Phi(\sigma')-\Phi(\mathcal N) \le\sum_{g\in E}c_g\bigl(H_{z_g+M_g}-H_{f_g}\bigr),
\]
where monotonicity of $H$ was used. Split

\[
H_{z_g+M_g}-H_{f_g}=H_{z_g}-H_{f_g}+H_{z_g+M_g}-H_{z_g} .
\]
By \eqref{eq:subadd}, the last difference is at most $H_{M_g}$. Therefore,

\[
0\le\sum_{g\in E}c_g\bigl(H_{z_g}-H_{f_g}\bigr)
+\sum_{g\in E}c_gH_{M_g} .
\]
The first sum is supported on $E(\mathcal N)$ and the second on the optimal forest. Rearranging proves~\eqref{eq:gen-reroute}.
\end{proof}

\subsection{The atomic teleport multigraph and the transport theorem}\label{sec:gen-teleport}

Fix an integer $q$ with $1\le q\le n$. Color every player independently and uniformly at random with one of $q$ colors, and let
\[
\chi(i)\in[q]
\]
denote the color of player $i$. For $T\in\mathcal T$ and $r\in[q]$, let
\[
C_r(T):=\{\zeta\in I(T):\chi(\zeta)=r\},\qquad
Y_r(T):=I(T)\setminus C_r(T).
\]
The players in $C_r(T)$ are the \emph{carriers} of color $r$ in $T$, and the players in $Y_r(T)$ are the \emph{movers} of color $r$ in $T$.

Next, we define the atomic teleport multigraph.

\begin{definition}\label{def:gen-teleport}
The labeled undirected multigraph $K_{T,r}$ has vertex set $V(\widehat T)$, contains every edge of $\widehat T$, and contains one separately labeled parallel edge

\[
\tau_\zeta=\{s_\zeta,t_\zeta\}
\]
for every carrier $\zeta\in C_r(T)$. The edges of $\widehat T$ are the \emph{tree edges} of $K_{T,r}$, and the edges $\tau_\zeta$ are its \emph{teleports}. The commodities of $K_{T,r}$ are the terminal pairs $(s_i,t_i)$ of the movers $i\in Y_r(T)$, each with unit demand; the pair $(s_i,t_i)$ is called the \emph{demand} of mover $i$.
\end{definition}

A teleport $\tau_\zeta$ represents the complete equilibrium path $N_\zeta$. Labeled parallel edges are kept distinct, even when several carriers have the same terminal pair.

We use the flow-cut theorem of Aumann and Rabani~\cite{Aumann_Rabani} in the following form. Let $K$ be a finite undirected multigraph in which every edge has a positive capacity, together with a finite nonempty family of \emph{commodities}; every commodity is a pair of distinct vertices of $K$ and has unit demand. A \emph{cut} of $K$ is a set $S\subseteq V(K)$. The \emph{capacity} of a cut $S$ is the sum of the capacities of the edges of $K$ with exactly one endpoint in $S$, and $S$ \emph{separates} a commodity if exactly one of the two vertices of the commodity lies in $S$. Let $\scut(K)$ be the minimum, over all cuts separating at least one commodity, of the capacity of the cut divided by the number of commodities that it separates. Let $\lambda^*(K)$ be the maximum concurrent-flow value of $K$, i.e., the largest $\lambda\ge0$ such that, simultaneously for all commodities, $\lambda$ units of flow can be routed between the two vertices of the commodity while the total flow through every edge is at most its capacity.

\begin{theorem}[{\cite{Aumann_Rabani}}]\label{thm:gen-flowcut}
There is an absolute constant $C_{\mathrm{fc}}$ such that every such multigraph $K$ with $m$ commodities satisfies

\[
\lambda^*(K)\ge\frac{\scut(K)}{C_{\mathrm{fc}}\log(m+1)} .
\]
\end{theorem}

\begin{remark}\label{rem:gen-flowcutform}
Theorem~\ref{thm:gen-flowcut} is the flow-cut gap of \cite{Aumann_Rabani} in the sparsest-cut normalization for unit demands, with the constant absorbed into $C_{\mathrm{fc}}$. It applies to capacitated multigraphs: merging each family of labeled parallel edges into one edge carrying the sum of their capacities changes neither cut capacities nor the concurrent-flow value, and a fractional flow on the merged graph is redistributed over the parallel labeled edges proportionally to their capacities, so that no labeled edge exceeds its own capacity. All per-label statements below refer to the labeled multigraph.
\end{remark}

Let $C_{\mathrm{fc}}$ be the constant of Theorem~\ref{thm:gen-flowcut}, and let
\[
\Gamma:=\max\{C_{\mathrm{fc}},16\},\qquad
C_D:=256\,\Gamma,\qquad C_R:=4\,\Gamma .
\]
For $L:=\log(n+2)$, define
\begin{equation}\label{eq:gen-DR}
D:=\bigl\lceil C_DqL^2\bigr\rceil,\qquad
R:=\lceil C_RqL\rceil.
\end{equation}

The following is the ``atomic transport'' result:

\begin{theorem}\label{thm:gen-transport}
With probability at least $1-(n+2)^{-2}$ over the coloring, simultaneously for every $T\in\mathcal T$ and every $r\in[q]$, every mover $i\in Y_r(T)$ has a simple path from $s_i$ to $t_i$ in $K_{T,r}$, called her \emph{atomic route}, such that
\begin{itemize}
\item[(i)] every tree edge of $K_{T,r}$ lies on at most $D$ atomic routes;
\item[(ii)] every teleport $\tau_\zeta$ of $K_{T,r}$ lies on at most $R$ atomic routes.
\end{itemize}
Moreover, for every color $r\in[q]$, replacing in the atomic routes of all movers of color $r$ each teleport $\tau_\zeta$ by the complete path $N_\zeta$, in the direction of traversal, and each tree edge by the path that it represents, gives a joint chained rerouting in the sense of Definition~\ref{def:gen-chained} with mover set $\{i\in[n]:\chi(i)\ne r\}$.
\end{theorem}

The proof of Theorem~\ref{thm:gen-transport} occupies the rest of this section. It has three steps. First, a Chernoff bound and a union bound over the cuts of the reduced trees show that, for every cut, the number of separated movers is at most $2q$ times the number of separated carriers, plus a term proportional to the number of crossing tree edges (Lemma~\ref{lem:gen-cutcount}). Second, with capacity $D$ on every tree edge and capacity $R$ on every teleport, the capacity of every cut that separates at least one demand exceeds the number of demands that it separates by the factor $2\Gamma L$, and the flow-cut gap of Theorem~\ref{thm:gen-flowcut} yields a fractional concurrent flow of value two (Lemma~\ref{lem:gen-fractional}). Third, scaling by one half and applying independent path rounding produces integral paths within the stated capacities (Lemmas~\ref{lem:gen-decomposition} and~\ref{lem:gen-rounding}).

\subsection{Concentration and cut counting}\label{sec:gen-cutcounting}

We use the following standard Chernoff estimates from~\cite{hagerup_rub}.

\begin{lemma}\label{lem:gen-chernofflower}
If $X$ is a sum of independent Bernoulli variables with mean $\mu$, then

\[
\Prb\,[X\le\mu/2]\le \eu^{-\mu/8} .
\]
\end{lemma}

\begin{proof}
For $\theta>0$, Markov's inequality and independence give

\[
\Prb\,[X\le\mu/2]\le\exp\Bigl(\frac{\theta\mu}2-(1-\eu^{-\theta})\mu\Bigr).
\]
Taking $\theta=\log2$ gives exponent $-(1-\log2)\mu/2\le-\mu/8$.
\end{proof}

\begin{lemma}\label{lem:gen-chernoffupper}
If $Z$ is a sum of independent Bernoulli variables and $\E Z\le u/2$, then

\[
\Prb\,[Z\ge u]\le\Bigl(\frac{\eu}4\Bigr)^{u/2} .
\]
\end{lemma}

\begin{proof}
For $\theta>0$,

\[
\Prb\,[Z\ge u]\le\exp\bigl(-\theta u+(\eu^\theta-1)\E Z\bigr).
\]

Taking $\theta=\log2$ and using $\E Z\le u/2$ proves the claim.
\end{proof}

For $T\in\mathcal T$, $r\in[q]$ and $S\subseteq V(\widehat T)$, define

\begin{align*}
\psi_T(S)&:=\bigl|\{a\in E(\widehat T):a\text{ has exactly one endpoint in }S\}\bigr|,\\
X^0_T(S)&:=\bigl|\{i\in I(T):|\{s_i,t_i\}\cap S|=1\}\bigr|,\\
\varphi_{T,r}(S)&:=\bigl|\{i\in I(T):\chi(i)=r,\;|\{s_i,t_i\}\cap S|=1\}\bigr|,\\
X_{T,r}(S)&:=\bigl|\{i\in I(T):\chi(i)\ne r,\;|\{s_i,t_i\}\cap S|=1\}\bigr| .
\end{align*}

In words, $\psi_T(S)$ is the number of tree edges of $K_{T,r}$ with exactly one endpoint in $S$, $\varphi_{T,r}(S)$ is the number of teleports of $K_{T,r}$ with exactly one endpoint in $S$, and $X_{T,r}(S)$ is the number of commodities of $K_{T,r}$ separated by $S$. Moreover, $X^0_T(S)=X_{T,r}(S)+\varphi_{T,r}(S)$. Next, we give simultaneous cut counting result:

\begin{lemma}\label{lem:gen-cutcount}
With probability at least $1-(n+2)^{-2}$, simultaneously for every $T,r,S$,

\begin{equation}\label{eq:gen-cutcount}
X_{T,r}(S)\le2q\varphi_{T,r}(S)+64q(\psi_T(S)+1)L .
\end{equation}

\end{lemma}

\begin{proof}
Fix $T,r,S$. The set of the $X^0_T(S)$ separated players is fixed before the coloring. Hence,

\[
\varphi_{T,r}(S)\sim\mathrm{Bin}\bigl(X^0_T(S),1/q\bigr).
\]

If
\[
X^0_T(S)\ge64q(\psi_T(S)+1)L,
\]
then Lemma~\ref{lem:gen-chernofflower} gives
\[
\Prb\Bigl[\varphi_{T,r}(S)<\frac{X^0_T(S)}{2q}\Bigr]
\le(n+2)^{-8(\psi_T(S)+1)} .
\]
A cut with exactly $y$ crossing tree edges is encoded by choosing those edges and assigning the $y+1$ resulting components to two sides; every vertex bipartition $S$ of $\widehat T$ is captured by such an encoding, because the crossing edge set of $S$ together with the side of each component of $\widehat T$ minus those edges determines $S$. Therefore, there are at most

\[
\binom{|E(\widehat T)|}{y}2^{y+1}
\]

such encodings. Let $p=(n+2)^{-8}$. For fixed $(T,r)$, the total failure probability is at most
\[
\sum_{y\ge0}\binom{|E(\widehat T)|}{y}2^{y+1}p^{y+1}
=2p(1+2p)^{|E(\widehat T)|}\le2p(1+2p)^{4n} .
\]
There are at most $n$ nonempty components and $q\le n$ colors. A second union bound gives total failure probability at most

\[
2n^2p(1+2p)^{4n}\le(n+2)^{-2} .
\]

Indeed, $8np\le8n(n+2)^{-8}\le1$ for every $n\ge1$, so $(1+2p)^{4n}\le \eu^{8np}\le \eu$, and hence

\[
2n^2p(1+2p)^{4n}\le2\eu\,n^2(n+2)^{-8}\le2\eu\,(n+2)^{-6}\le(n+2)^{-2},
\]

because $2\eu\le(n+2)^4$ for every $n\ge1$.

Assume no bad event occurs. If the displayed largeness condition holds, then

\[
X_{T,r}(S)\le X^0_T(S)\le2q\varphi_{T,r}(S).
\]

Otherwise,
\[
X_{T,r}(S)\le X^0_T(S)<64q(\psi_T(S)+1)L .
\]
These cases imply \eqref{eq:gen-cutcount}.
\end{proof}

\subsection{Fractional and integral atomic routing}\label{sec:gen-routing}

Next, we obtain a result on fractional atomic routing:

\begin{lemma}\label{lem:gen-fractional}
On the event of Lemma~\ref{lem:gen-cutcount}, for every $T\in\mathcal T$ and every $r\in[q]$ with $Y_r(T)\ne\emptyset$, the multigraph $K_{T,r}$, with capacity $D$ on every tree edge and capacity $R$ on every teleport, satisfies $\lambda^*(K_{T,r})\ge2$.
\end{lemma}

\begin{proof}
Fix a cut $S\subseteq V(\widehat T)$ separating at least one commodity of $K_{T,r}$. Since $\widehat T$ is connected and all demand endpoints lie in it, $\psi_T(S)\ge1$, so $\psi_T(S)+1\le2\psi_T(S)$. By~\eqref{eq:gen-cutcount},

\[
X_{T,r}(S)\le2q\varphi_{T,r}(S)+128q\psi_T(S)L .
\]

The cut capacity is at least

\begin{align*}
D\psi_T(S)+R\varphi_{T,r}(S)
&\ge256\Gamma qL^2\psi_T(S)+4\Gamma qL\varphi_{T,r}(S)\\
&=2\Gamma L\bigl(128qL\psi_T(S)+2q\varphi_{T,r}(S)\bigr)
\ge2\Gamma L\,X_{T,r}(S).
\end{align*}

Thus $\scut(K_{T,r})\ge2\Gamma L$. The number of commodities is at most $n$, so Theorem~\ref{thm:gen-flowcut} gives
\[
\lambda^*(K_{T,r})\ge\frac{2\Gamma L}{C_{\mathrm{fc}}\log(n+1)}\ge2 .
\]
\end{proof}

We show a simple-path decomposition result: 

\begin{lemma}\label{lem:gen-decomposition}
A nonnegative unit fractional flow for one commodity in an undirected labeled multigraph is a convex combination of simple labeled source--sink paths, with path weight on every labeled edge no greater than its fractional load.
\end{lemma}

\begin{proof}
Pass to the bidirected graph and cancel opposite flows on every labeled edge. Repeatedly choose a simple positive-flow source--sink path, subtract the minimum flow on its arcs, and record that amount as the path's weight. When no source--sink flow remains, delete residual circulations. The recorded weights sum to one, and no edge receives more recorded weight than its initial load.
\end{proof}

We obtain the following, independent path rounding result: 

\begin{lemma}\label{lem:gen-rounding}
Let $T\in\mathcal T$ and $r\in[q]$ be such that $Y_r(T)\ne\emptyset$ and $\lambda^*(K_{T,r})\ge2$, where every tree edge of $K_{T,r}$ has capacity $D$ and every teleport has capacity $R$. Then there is a family of simple paths in $K_{T,r}$, one from $s_i$ to $t_i$ for every mover $i\in Y_r(T)$, such that every tree edge lies on at most $D$ and every teleport on at most $R$ of these paths.
\end{lemma}

\begin{proof}
We employ the randomized path-rounding technique of Raghavan and Thompson~\cite{raghavan_thompson} [Section 3], adapted to heterogeneous edge capacities. 
Scale a two-unit concurrent flow by one half. Every demand then has value one and every edge has fractional load at most half its assigned capacity.
Decompose each commodity by Lemma~\ref{lem:gen-decomposition}, and independently select one path according to its decomposition weights.

For a labeled edge of capacity $u\in\{D,R\}$, the selected load $Z$ is a sum of independent Bernoulli variables with $\E Z\le u/2$. By Lemma~\ref{lem:gen-chernoffupper},
\[
\Prb\,[Z\ge u]\le(\eu/4)^{u/2} .
\]
The multigraph has fewer than $5n$ labeled edges, and $u\ge R\ge64L$. Hence, the probability of any overload is less than

\[
5n(\eu/4)^{32L}<1 .
\]

Therefore, a valid integral path family exists.
\end{proof}

\begin{proof}[Proof of Theorem~\ref{thm:gen-transport}]
By Lemma~\ref{lem:gen-cutcount}, with probability at least $1-(n+2)^{-2}$ the cut-counting event holds simultaneously for all $T,r,S$. Fix such a coloring. For each pair $(T,r)$ with $Y_r(T)\ne\emptyset$, Lemmas~\ref{lem:gen-fractional} and~\ref{lem:gen-rounding} give a family of atomic routes satisfying (i) and (ii). For the fixed coloring, Lemma~\ref{lem:gen-rounding} is applied to each pair $(T,r)$ separately and yields a family of atomic routes for that pair. Since the load bounds for $(T,r)$
involve only the edges of $K_{T,r}$, these families can be chosen independently
of one another, and no union bound over the pairs is needed.

A simple path in the labeled multigraph $K_{T,r}$ alternates uniquely between maximal tree subpaths and teleports. Fix a color $r\in[q]$ and let $W:=\{i\in[n]:\chi(i)\ne r\}$. For a mover $i\in Y_r(T)$, replace in her atomic route every teleport $\tau_\zeta$ by the complete equilibrium path $N_\zeta$, traversed in the direction in which the route traverses $\tau_\zeta$, and every maximal tree subpath by the path of $T$ that it represents (Lemma~\ref{lem:gen-reduction}). This preserves the endpoints of all segments and yields a walk of the form required by Definition~\ref{def:gen-chained}: every adopted carrier $\zeta$ has color $r$ and lies in $I(T)$, hence belongs to $I(T)\setminus W$. Simplicity of the atomic route ensures that no teleport is used twice by one mover. Expanding the reduced edges preserves connector loads by Lemma~\ref{lem:gen-reduction}.
\end{proof}

\section{The global comparison profiles}\label{sec:gen-profiles}

Fix a coloring for which the event of Theorem~\ref{thm:gen-transport} occurs, together with atomic routes as in that theorem. For each color $r\in[q]$, define one global comparison profile $\mathcal R_r$ simultaneously in every optimal component:
\begin{itemize}
\item every color-$r$ player remains on her equilibrium path and acts as a carrier;
\item every other player follows her atomic route from Theorem~\ref{thm:gen-transport}, with each teleport replaced by the complete path of its carrier.
\end{itemize}
For a carrier $\zeta$ of color $r$, let $\rho_r(\zeta)$ be the number of movers whose atomic route uses $\tau_\zeta$. Then

\begin{equation}\label{eq:gen-rhoR}
\rho_r(\zeta)\le R .
\end{equation}

By Theorem~\ref{thm:gen-transport}(i) and Lemma~\ref{lem:gen-reduction}, every optimal-forest edge $a$ satisfies $M_a\le D$ in every $\mathcal R_r$. For $e\in E(\mathcal N)$, let $\ell_{e,r},\delta_{e,r}$ be the quantities $\ell_e,\delta_e$ defined after Definition~\ref{def:gen-chained} for the joint chained rerouting $\mathcal R_r$, and let

\[
z_{e,r}:=f_e-\ell_{e,r}+\delta_{e,r} .
\]

Because the nonmovers in $\mathcal R_r$ are exactly the color-$r$ players,

\begin{align}
f_e-\ell_{e,r}&=\bigl|\{\zeta\in U(e):\chi(\zeta)=r\}\bigr|,\label{eq:gen-stay}\\
\delta_{e,r}&=\sum_{\substack{\zeta\in U(e)\\ \chi(\zeta)=r}}\rho_r(\zeta),\label{eq:gen-delta}\\
z_{e,r}&=\sum_{\substack{\zeta\in U(e)\\ \chi(\zeta)=r}}\bigl(1+\rho_r(\zeta)\bigr).\label{eq:gen-z}
\end{align}

Since every player is a carrier in exactly one color,
\begin{equation}\label{eq:gen-sumdelta}
\sum_{r=1}^q\delta_{e,r}=\sum_{\zeta\in U(e)}\rho_{\chi(\zeta)}(\zeta)\le Rf_e .
\end{equation}

Apply Lemma~\ref{lem:gen-reroute} to every $\mathcal R_r$ and sum over $r$. Define
\[
B(e):=\sum_{r=1}^q\bigl(H_{f_e}-H_{z_{e,r}}\bigr).
\]
Then,
\begin{equation}\label{eq:gen-master}
\sum_{e\in E(\mathcal N)}c_eB(e)\le qH_D\,\OPT .
\end{equation}

\begin{proof}[Proof of \eqref{eq:gen-stay}--\eqref{eq:gen-master}]
In profile $\mathcal R_r$, exactly the color-$r$ players do not move. Therefore, among the $f_e$ old users of $e$, precisely $|\{\zeta\in U(e):\chi(\zeta)=r\}|$ remain, proving \eqref{eq:gen-stay}. Every adopted occurrence of $e$ comes from a carrier $\zeta$ with $e\in N_\zeta$, and carrier $\zeta$ is adopted $\rho_r(\zeta)$ times; since no mover uses the teleport $\tau_\zeta$ twice, this counts each adoption once, proving~\eqref{eq:gen-delta}. Their sum is~\eqref{eq:gen-z}.

Every $\zeta\in U(e)$ is a carrier only in color $\chi(\zeta)$, and Theorem~\ref{thm:gen-transport} gives $\rho_{\chi(\zeta)}(\zeta)\le R$. Summing~\eqref{eq:gen-delta} proves \eqref{eq:gen-sumdelta}.

For a fixed color, every optimal-forest edge $a$ satisfies $M_a\le D$, so the right side of \eqref{eq:gen-reroute} is at most
\[
H_D\sum_{T\in\mathcal T}c(T)=H_D\,\OPT .
\]
Summing over all $q$ colors proves \eqref{eq:gen-master}.
\end{proof}

The following gives a bound on credit on low-load edges: 

\begin{lemma}\label{lem:gen-credit}
For every equilibrium edge $e$,

\[
B(e)\ge qH_{f_e}-f_eH_{1+R} .
\]
In particular, if $G\ge1$ is an integer with $f_e\le G$ and

\begin{equation}\label{eq:gen-lowcond}
GH_{1+R}\le\frac q2,
\end{equation}
then $B(e)\ge\frac q2H_{f_e}$.
\end{lemma}

\begin{proof}
By \eqref{eq:gen-z} and repeated use of \eqref{eq:subadd},
\[
H_{z_{e,r}}\le\sum_{\substack{\zeta\in U(e)\\ \chi(\zeta)=r}}H_{1+\rho_r(\zeta)} .
\]
Summing over $r$ counts every $\zeta\in U(e)$ exactly once. By~\eqref{eq:gen-rhoR},

\[
\sum_{r=1}^qH_{z_{e,r}}\le f_eH_{1+R} .
\]

Hence,
\[
B(e)=qH_{f_e}-\sum_rH_{z_{e,r}}\ge qH_{f_e}-f_eH_{1+R} .
\]

If $f_e\le G$ and \eqref{eq:gen-lowcond} holds, then, since $H_{f_e}\ge1$ for the equilibrium edge $e$,
\[
B(e)\ge qH_{f_e}-f_eH_{1+R}\ge qH_{f_e}-GH_{1+R}\ge qH_{f_e}-\frac q2\ge\frac q2H_{f_e} .
\]
\end{proof}

We show the deterministic damage bound:

\begin{lemma}\label{lem:gen-damage}
For every equilibrium edge $e$,

\begin{equation}\label{eq:gen-damage}
B(e)\ge -q\log\Bigl(1+\frac Rq\Bigr).
\end{equation}

\end{lemma}

\begin{proof}
For every color,
\[
z_{e,r}=f_e-\ell_{e,r}+\delta_{e,r}\le f_e+\delta_{e,r} .
\]
By monotonicity and \eqref{eq:logbound},
\[
H_{z_{e,r}}-H_{f_e}\le\log\Bigl(1+\frac{\delta_{e,r}}{f_e}\Bigr).
\]
Therefore,
\[
-B(e)\le\sum_{r=1}^q\log\Bigl(1+\frac{\delta_{e,r}}{f_e}\Bigr).
\]
The function $\log(1+x)$ is concave, so Jensen's inequality and~\eqref{eq:gen-sumdelta} give
\[
-B(e)\le q\log\Bigl(1+\frac{\sum_r\delta_{e,r}}{qf_e}\Bigr) \le q\log\Bigl(1+\frac Rq\Bigr).
\]
This is~\eqref{eq:gen-damage}.
\end{proof}

\section{Threshold bands and the proof of the main theorem}\label{sec:gen-main}

Recall $L=\log(n+2)$, and let
\[
a_0:=\log(2+C_RL),\qquad C_0:=2+\log(12C_R) .
\]
For an integer $G\ge1$ define

\begin{equation}\label{eq:gen-Sq}
\eta(G):=2\bigl(\log G+\log L+C_0\bigr),\qquad
q(G):=\lceil 4G\,\eta(G)\rceil ,
\end{equation}
and let $R(G)$ and $D(G)$ be given by \eqref{eq:gen-DR} with $q=q(G)$. All parameters are now explicit functions of the threshold $G$. For a threshold $G$, let
\[
\cost_{\le}(G):=\sum_{e\in E(\mathcal N):\,f_e\le G}c_e,\qquad
\cost_{>}(G):=\sum_{e\in E(\mathcal N):\,f_e>G}c_e ,
\qquad
G^\ast:=\Bigl\lfloor\frac{n}{12\log n}\Bigr\rfloor .
\]

In the following, we show parameter properties.

\begin{lemma}\label{lem:gen-params}
For every integer $G\ge1$:
\begin{itemize}
\item[(i)] if $G\le G^\ast$ and $n$ is sufficiently large, then $q(G)\le n$;
\item[(ii)] $H_{1+R(G)}\le \eta(G)$, and hence $G\,H_{1+R(G)}\le q(G)/4$;
\item[(iii)] $\log\bigl(1+R(G)/q(G)\bigr)\le a_0$;
\item[(iv)] $H_{D(G)}\le\log G+\log \eta(G)+2\log L+\log(10C_D)+1$.
\end{itemize}
\end{lemma}

\begin{proof}
Fix an integer $G\ge1$ and write $\eta=\eta(G)$, $q=q(G)$, $R=R(G)$, $D=D(G)$. Note $\eta\ge 2C_0\ge 2$ and $G\eta\ge1$.

(i) For all sufficiently large $n$ one has $\log L+C_0\le\frac12\log n$, hence for every $G\le G^\ast\le n$,

\[
\eta(G)\le 2\bigl(\log n+\tfrac12\log n\bigr)=3\log n,
\qquad
4G\eta(G)\le 12G\log n\le 12\log n\cdot\frac{n}{12\log n}=n .
\]

Since $n$ is an integer, $q(G)=\lceil 4G\eta(G)\rceil\le n$.

(ii) Because $G\eta\ge1$, $q\le 4G\eta+1\le 5G\eta$. Hence $R\le C_RqL+1$ gives

\[
1+R\le 5C_R\,G\eta L+2\le 12C_R\,G\eta L ,
\]

the last step because $7C_RG\eta L\ge 7C_R\ge 2$. By \eqref{eq:gen-Hint},

\[
H_{1+R}\le 1+\log(1+R)\le 1+\log(12C_R)+\log G+\log \eta+\log L .
\]

Since $\eta\ge2$, $\log \eta\le \eta/2$, and $\eta/2=\log G+\log L+C_0$. Therefore,
\[
H_{1+R}\le 1+\log(12C_R)+\log G+\log L+\frac{\eta}{2}
=\frac{\eta}{2}+\frac{\eta}{2}-C_0+1+\log(12C_R)=\eta-1\le \eta .
\]
Since $q\ge 4G\eta$, it follows that $GH_{1+R}\le G\eta\le q/4$.

(iii) $R/q\le C_RL+1/q\le C_RL+1$, so $\log(1+R/q)\le\log(2+C_RL)=a_0$.

(iv) $D\le C_DqL^2+1\le 2C_DqL^2\le 10C_D\,G\eta L^2$, and by \eqref{eq:gen-Hint}
\[
H_D\le 1+\log D\le 1+\log(10C_D)+\log G+\log \eta+2\log L .
\]
None of (ii)--(iv) uses any property of $G$ beyond $G\ge1$.
\end{proof}

\begin{lemma}\label{lem:gen-threshold}
For every integer $1\le G\le G^\ast$ and all sufficiently large $n$,
\begin{equation}\label{eq:gen-threshold}
\sum_{e\in E(\mathcal N):\,f_e\le G}c_eH_{f_e}\;\le\;2H_{D(G)}\,\OPT\;+\;2a_0\,\cost_{>}(G).
\end{equation}
\end{lemma}

\begin{proof}
Let $1\le G\le G^\ast$ and let $n$ be large enough for Lemma~\ref{lem:gen-params}(i), so that $q:=q(G)\le n$ and Theorem~\ref{thm:gen-transport} applies with $q$ colors and the capacities $D=D(G)$, $R=R(G)$. Fix a coloring and atomic routes as in Section~\ref{sec:gen-profiles}; then \eqref{eq:gen-master} holds.

Let $e\in E(\mathcal N)$ with $f_e\le G$. By Lemma~\ref{lem:gen-params}(ii), $GH_{1+R}\le\frac q4\le\frac q2$, so condition \eqref{eq:gen-lowcond} holds and Lemma~\ref{lem:gen-credit} gives

\[
B(e)\ge\frac q2H_{f_e} .
\]

Let $e\in E(\mathcal N)$ be arbitrary. By Lemma~\ref{lem:gen-damage} and Lemma~\ref{lem:gen-params}(iii), $B(e)\ge-q\log(1+R/q)\ge-qa_0$. Inserting both lower bounds into~\eqref{eq:gen-master},

\[
\frac q2\sum_{f_e\le G}c_eH_{f_e}-qa_0\sum_{f_e>G}c_e
\le\sum_{e\in E(\mathcal N)}c_eB(e)\le qH_D\,\OPT ,
\]

and dividing by $q/2$ gives \eqref{eq:gen-threshold}.
\end{proof}

\begin{proof}[Proof of Theorem~\ref{thm:main-general}]
Throughout, $n$ is sufficiently large. Let
\[
G_0:=\lceil L^4\rceil,\qquad G_j:=\min\{G^\ast,\,G_{j-1}^2\}\quad(j\ge1),
\]
and let $J$ be the first index with $G_J=G^\ast$; for large $n$, $G_0<G^\ast$, so $J\ge1$. For $j<J$ the minimum is not attained at $G^\ast$, so $G_j=G_0^{\,2^j}$ and $\log G_j=2^j\log G_0$ for $0\le j<J$; in particular

\begin{equation}\label{eq:gen-K}
J\le\Bigl\lceil\log_2\frac{\log G^\ast}{\log G_0}\Bigr\rceil\le\log_2\log n
\end{equation}

for large $n$. Let $\Xi_j:=\cost_{>}(G_j)$ for $0\le j\le J$.

First, we upper bound edges above $G^\ast$.
Every edge with $f_e>G^\ast$ has $H_{f_e}\ge H_{G^\ast+1}\ge\log(G^\ast+2)\ge \log n-\log(12\log n)$, so by \eqref{eq:gen-potopt} and \eqref{eq:gen-Hint}

\begin{equation}\label{eq:gen-top}
\Xi_J\le\frac{\Phi(\mathcal N)}{H_{G^\ast+1}}\le\frac{1+\log n}{\log n-\log(12\log n)}\,\OPT
=(1+o(1))\,\OPT .
\end{equation}

Next, we bound band steps.
Fix $1\le j\le J$. Every edge with $G_{j-1}<f_e\le G_j$ has $f_e\ge G_{j-1}+1$ and hence $H_{f_e}\ge H_{G_{j-1}+1}$. Since $G_j\le G^\ast$, Lemma~\ref{lem:gen-threshold} applies at the threshold $G_j$ and gives

\[
H_{G_{j-1}+1}\bigl(\Xi_{j-1}-\Xi_j\bigr)
\le\sum_{G_{j-1}<f_e\le G_j}c_eH_{f_e}
\le\sum_{f_e\le G_j}c_eH_{f_e}
\le 2H_{D(G_j)}\,\OPT+2a_0\,\Xi_j .
\]

Rearranging,

\begin{equation}\label{eq:gen-bandstep}
\Xi_{j-1}\le A_j\,\OPT+(1+\mu_j)\,\Xi_j,\qquad
A_j:=\frac{2H_{D(G_j)}}{H_{G_{j-1}+1}},\qquad
\mu_j:=\frac{2a_0}{H_{G_{j-1}+1}} .
\end{equation}

Next, we bound the coefficients.
Since $G_j\le G_{j-1}^2$, $\log G_j\le 2\log G_{j-1}$. Since $G_j\le n$, $\eta(G_j)\le 3\log n\le 3L$ for large $n$, so $\log \eta(G_j)\le\log L+\log 3$. By Lemma~\ref{lem:gen-params}(iv), with $c_1:=\log3+\log(10C_D)+1$,

\[
H_{D(G_j)}\le 2\log G_{j-1}+3\log L+c_1 .
\]

As $\log G_{j-1}\ge\log G_0\ge 4\log L$, we have $3\log L\le\frac34\log G_{j-1}$, and together with $H_{G_{j-1}+1}\ge\log(G_{j-1}+2)\ge\log G_{j-1}$,

\begin{equation}\label{eq:gen-Aj}
A_j\le\frac{2\bigl(\frac{11}{4}\log G_{j-1}+c_1\bigr)}{\log G_{j-1}}
\le\frac{11}{2}+\frac{2c_1}{4\log L}=\frac{11}{2}+o(1)
\qquad(1\le j\le J).
\end{equation}

For the damage coefficients, $j-1<J$ gives $\log G_{j-1}=2^{j-1}\log G_0\ge 2^{j+1}\log L$, and $a_0=\log(2+C_RL)\le\log L+\log(C_R+1)$ for $L\ge2$. Hence, with $c_2:=\log(C_R+1)$,

\begin{equation}\label{eq:gen-muj}
\mu_j\le\frac{2\bigl(\log L+c_2\bigr)}{2^{j+1}\log L}=\frac{1+c_2/\log L}{2^{j}},
\qquad
\sum_{j=1}^{J}\mu_j\le 1+\frac{c_2}{\log L},
\qquad
\prod_{j=1}^{J}(1+\mu_j)\le \eu^{1+c_2/\log L}=\eu^{1+o(1)} .
\end{equation}

\medskip\noindent\emph{Unrolling.}
Iterating \eqref{eq:gen-bandstep} from $j=1$ to $J$ and using \eqref{eq:gen-top},

\[
\Xi_0\le\sum_{j=1}^{J}A_j\prod_{i=1}^{j-1}(1+\mu_i)\,\OPT+\prod_{i=1}^{J}(1+\mu_i)\,\Xi_J
\le \eu^{1+o(1)}\Bigl(\bigl(\tfrac{11}{2}+o(1)\bigr)J+1+o(1)\Bigr)\OPT .
\]

With \eqref{eq:gen-K},

\begin{equation}\label{eq:gen-Xi0}
\Xi_0=\cost_{>}(G_0)\le\Bigl(\frac{11\eu}{2\log 2}+o(1)\Bigr)\log\log n\;\OPT .
\end{equation}

Note that $\sum_j\mu_j$ converges: the thresholds are squared while $a_0$ is fixed, so the damage terms do not compound.

Last, we bound the lowest band.
Since $G_0\le G^\ast$, Lemma~\ref{lem:gen-threshold} applies at $G_0$. Using $H_{f_e}\ge1$ on the left-hand side,
\[
\cost_{\le}(G_0)\le\sum_{f_e\le G_0}c_eH_{f_e}\le 2H_{D(G_0)}\,\OPT+2a_0\,\Xi_0 .
\]
Here $\log G_0\le 4\log L+1$ and $\log \eta(G_0)\le\log L+O(1)$, so by Lemma~\ref{lem:gen-params}(iv) $H_{D(G_0)}\le 7\log L+O(1)=O(\log\log n)$, while $a_0=\log L+O(1)$ and $\log L=(1+o(1))\log\log n$. Together with \eqref{eq:gen-Xi0},

\[
\cost_{\le}(G_0)\le\Bigl(\frac{11\eu}{\log 2}+o(1)\Bigr)(\log\log n)^2\,\OPT .
\]

Adding \eqref{eq:gen-Xi0},

\[
\cost(\mathcal N)=\cost_{\le}(G_0)+\cost_{>}(G_0)
\le\Bigl(\frac{11\eu}{\log 2}+o(1)\Bigr)(\log\log n)^2\,\OPT .
\]
This proves the precise asymptotic statement for sufficiently large $n$.  Since $\mathcal N$ is a Nash equilibrium, the cheapest equilibrium costs no more.
\end{proof}

\begin{remark}\label{rem:gen-twofactors}
The two factors $\log\log n$ have different sources. One is the number $J=\Theta(\log\log n)$ of bands. The other is $a_0=\Theta(\log\log n)$, which is the logarithm of the ratio $R/q=\Theta(L)$ between the bound $R$ on the number of movers per carrier and the number $q$ of colors; this ratio is forced by the flow-cut gap. The factor $a_0$ enters only through the lowest band, where the credit of a low-load edge is merely $\Theta(q)$, whereas in every higher band it is divided by $H_{G_{j-1}+1}$. Using instead the global estimate $\cost_{>}(G)\le\frac{H_n}{H_{G+1}}\OPT$ at a single threshold and balancing gives only $O(\sqrt{\log n\,\log\log n})$.
\end{remark}

\begin{corollary}\label{cor:gen-adaptive}
If a potential minimizer has maximum edge load $F$, then the same argument with $G=F$ gives $\cost(\mathcal N)=O(\log F+\log\log n)\,\OPT$, which improves the upper bound when $F$ is low enough.
\end{corollary}

\begin{proof}
Take $G=F$ in \eqref{eq:gen-Sq} and \eqref{eq:gen-DR}. Lemma~\ref{lem:gen-params}(ii) gives $FH_{1+R}\le q/4$.

Suppose first that $q\le n$. Then Theorem~\ref{thm:gen-transport} applies, and the proof of  Lemma~\ref{lem:gen-threshold} goes through verbatim. Every equilibrium edge is low, so $\cost_{>}(F)=0$ and \eqref{eq:gen-threshold} gives

\[
\cost(\mathcal N)\le\sum_{f_e\le F}c_eH_{f_e}\le 2H_D\,\OPT .
\]

Moreover,

\[
q=O\bigl(F(\log F+\log L)\bigr),\qquad\log D=O(\log F+\log L),
\]
so $H_D=O(\log F+\log L)$.

If $q>n$, the same upper estimate on $q$ implies
\[
\log n<\log q=O(\log F+\log L).
\]
The classical bound $\cost(\mathcal N)\le H_n\,\OPT$ then gives the same conclusion. Finally, if $F=(\log n)^{O(1)}$, both $\log F$ and $\log L$ are $O(\log\log n)$.
\end{proof}

\section{Conclusion}\label{sec:conclusion}

Both upper bounds are proved for global minimizers of Rosenthal's potential. By~\cite{kawase_makino}, there are undirected broadcast instances in which the cost of every global potential minimizer is $\Omega(\sqrt{\log\log n})\,\OPT$; hence no argument that bounds the cost of global potential minimizers can prove an upper bound of $o(\sqrt{\log\log n})$ on $\PoS$, neither for multicast games nor for the general game. We believe the true $\PoS$ of the general undirected game to be constant; proving this requires a different equilibrium selection.

\section*{Acknowledgements}
AI tools were used in generating the proof for the general network design game, namely, in reduction of the problem to extremal multi-commodity flow problem.

Independently and in parallel with this work, Huang and Yuan~\cite{huang_yuan} proved an $O(\log\log n)$ upper bound on the price of stability of undirected multicast Shapley network-design games, which is the asymptotic statement of Theorem~\ref{thm:main-multicast}. The author became aware of~\cite{huang_yuan} only at the last stage of working on the results presented here.

\bibliographystyle{plain}
\bibliography{sample}

@article{Li2009,
  author       = {Jian Li},
  title        = {{An O(log(n)/log(log(n))) upper bound on the price of stability for                   undirected Shapley network design games}},
  journal      = {Inf. Process. Lett.},
  volume       = {109},
  number       = {15},
  pages        = {876--878},
  year         = {2009},
  url          = {https://doi.org/10.1016/j.ipl.2009.04.015},
  doi          = {10.1016/J.IPL.2009.04.015},
  bibsource    = {dblp computer science bibliography, https://dblp.org}
}

@article{AnshelevichEtAl2008,
  author       = {Elliot Anshelevich and
                  Anirban Dasgupta and
                  Jon M. Kleinberg and
                  {\'{E}}va Tardos and
                  Tom Wexler and
                  Tim Roughgarden},
  title        = {The Price of Stability for Network Design with Fair Cost Allocation},
  journal      = {{SIAM} J. Comput.},
  volume       = {38},
  number       = {4},
  pages        = {1602--1623},
  year         = {2008},
  url          = {https://doi.org/10.1137/070680096},
  doi          = {10.1137/070680096},
  bibsource    = {dblp computer science bibliography, https://dblp.org}
}

@article{mamageishvilietal,
  author       = {Akaki Mamageishvili and
                  Mat{\'{u}}s Mihal{\'{a}}k and
                  Simone Montemezzani},
  title        = {Improved bounds on equilibria solutions in the network design game},
  journal      = {Int. J. Game Theory},
  volume       = {47},
  number       = {4},
  pages        = {1113--1135},
  year         = {2018},
  url          = {https://doi.org/10.1007/s00182-017-0600-z},
  doi          = {10.1007/S00182-017-0600-Z},
  bibsource    = {dblp computer science bibliography, https://dblp.org}
}

@inproceedings{disseretal,
  author       = {Yann Disser and
                  Andreas Emil Feldmann and
                  Max Klimm and
                  Mat{\'{u}}s Mihal{\'{a}}k},
  editor       = {Paul G. Spirakis and
                  Maria J. Serna},
  title        = {{Improving the $H_k$-Bound on the Price
                  of Stability in Undirected Shapley Network Design Games}},
  booktitle    = {Algorithms and Complexity, 8th International Conference, {CIAC} 2013,
                  Barcelona, Spain, May 22-24, 2013. Proceedings},
  series       = {Lecture Notes in Computer Science},
  volume       = {7878},
  pages        = {158--169},
  publisher    = {Springer},
  year         = {2013},
  url          = {https://doi.org/10.1007/978-3-642-38233-8\_14},
  doi          = {10.1007/978-3-642-38233-8\_14},
  bibsource    = {dblp computer science bibliography, https://dblp.org}
}

@article{rosenthal,
    author = {Robert W. Rosenthal},
    title = {A class of games possessing pure-strategy Nash equilibria},
    journal = {International Journal of Game Theory},
    pages = {65–67},
    volume = {2},
    year = {1973} 
}

@article{broadcast_constant,
  author       = {Vittorio Bil{\`{o}} and
                  Michele Flammini and
                  Luca Moscardelli},
  title        = {The price of stability for undirected broadcast network design with
                  fair cost allocation is constant},
  journal      = {Games Econ. Behav.},
  volume       = {123},
  pages        = {359--376},
  year         = {2020},
  url          = {https://doi.org/10.1016/j.geb.2014.09.010},
  doi          = {10.1016/J.GEB.2014.09.010},
  bibsource    = {dblp computer science bibliography, https://dblp.org}
}

@article{lower_bounds,
  author       = {Vittorio Bil{\`{o}} and
                  Ioannis Caragiannis and
                  Angelo Fanelli and
                  Gianpiero Monaco},
  title        = {Improved Lower Bounds on the Price of Stability of Undirected Network
                  Design Games},
  journal      = {Theory Comput. Syst.},
  volume       = {52},
  number       = {4},
  pages        = {668--686},
  year         = {2013},
  url          = {https://doi.org/10.1007/s00224-012-9411-6},
  doi          = {10.1007/S00224-012-9411-6},
  bibsource    = {dblp computer science bibliography, https://dblp.org}
}

@inproceedings{constant_multicast_special,
  author       = {Rupert Freeman and
                  Samuel Haney and
                  Debmalya Panigrahi},
  editor       = {Yang Cai and
                  Adrian Vetta},
  title        = {On the Price of Stability of Undirected Multicast Games},
  booktitle    = {Web and Internet Economics - 12th International Conference, {WINE}
                  2016, Montreal, Canada, December 11-14, 2016, Proceedings},
  series       = {Lecture Notes in Computer Science},
  volume       = {10123},
  pages        = {354--368},
  publisher    = {Springer},
  year         = {2016},
  url          = {https://doi.org/10.1007/978-3-662-54110-4\_25},
  doi          = {10.1007/978-3-662-54110-4\_25},
  bibsource    = {dblp computer science bibliography, https://dblp.org}
}

@inproceedings{logloglogn,
  author       = {Euiwoong Lee and
                  Katrina Ligett},
  editor       = {Michael J. Kearns and
                  R. Preston McAfee and
                  {\'{E}}va Tardos},
  title        = {Improved bounds on the price of stability in network cost sharing
                  games},
  booktitle    = {Proceedings of the fourteenth {ACM} Conference on Electronic Commerce,
                  {EC} 2013, Philadelphia, PA, USA, June 16-20, 2013},
  pages        = {607--620},
  publisher    = {{ACM}},
  year         = {2013},
  url          = {https://doi.org/10.1145/2492002.2482562},
  doi          = {10.1145/2492002.2482562},
  bibsource    = {dblp computer science bibliography, https://dblp.org}
}

@inproceedings{loglogn,
  author       = {Amos Fiat and
                  Haim Kaplan and
                  Meital Levy and
                  Svetlana Olonetsky and
                  Ronen Shabo},
  editor       = {Michele Bugliesi and
                  Bart Preneel and
                  Vladimiro Sassone and
                  Ingo Wegener},
  title        = {On the Price of Stability for Designing Undirected Networks with Fair
                  Cost Allocations},
  booktitle    = {Automata, Languages and Programming, 33rd International Colloquium,
                  {ICALP} 2006, Venice, Italy, July 10-14, 2006, Proceedings, Part {I}},
  series       = {Lecture Notes in Computer Science},
  volume       = {4051},
  pages        = {608--618},
  publisher    = {Springer},
  year         = {2006},
  url          = {https://doi.org/10.1007/11786986\_53},
  doi          = {10.1007/11786986\_53},
  bibsource    = {dblp computer science bibliography, https://dblp.org}
}

@article{Aumann_Rabani,
  author       = {Yonatan Aumann and
                  Yuval Rabani},
  title        = {An \emph{O}(log \emph{k}) Approximate Min-Cut Max-Flow Theorem and
                  Approximation Algorithm},
  journal      = {{SIAM} J. Comput.},
  volume       = {27},
  number       = {1},
  pages        = {291--301},
  year         = {1998},
  url          = {https://doi.org/10.1137/S0097539794285983},
  doi          = {10.1137/S0097539794285983},
  bibsource    = {dblp computer science bibliography, https://dblp.org}
}

@article{raghavan_thompson,
  author       = {Prabhakar Raghavan and
                  Clark D. Thompson},
  title        = {Randomized rounding: a technique for provably good algorithms and                 algorithmic proofs},
  journal      = {Comb.},
  volume       = {7},
  number       = {4},
  pages        = {365--374},
  year         = {1987},
  url          = {https://doi.org/10.1007/BF02579324},
  doi          = {10.1007/BF02579324},
  bibsource    = {dblp computer science bibliography, https://dblp.org}
}

@article{hagerup_rub,
  author       = {Torben Hagerup and
                  Christine R{\"{u}}b},
  title        = {A Guided Tour of Chernoff Bounds},
  journal      = {Inf. Process. Lett.},
  volume       = {33},
  number       = {6},
  pages        = {305--308},
  year         = {1990},
  url          = {https://doi.org/10.1016/0020-0190(90)90214-I},
  doi          = {10.1016/0020-0190(90)90214-I},
  bibsource    = {dblp computer science bibliography, https://dblp.org}
}

@article{kawase_makino,
  author       = {Yasushi Kawase and
                  Kazuhisa Makino},
  title        = {Nash equilibria with minimum potential in undirected broadcast games},
  journal      = {Theor. Comput. Sci.},
  volume       = {482},
  pages        = {33--47},
  year         = {2013},
  url          = {https://doi.org/10.1016/j.tcs.2013.02.031},
  doi          = {10.1016/J.TCS.2013.02.031},
  bibsource    = {dblp computer science bibliography, https://dblp.org}
}

@article{huang_yuan,
  author       = {Jingyuan Huang and Yang Yuan},
  title        = {An $O(loglogn)$ Upper Bound on the Price of Stability for Undirected Multicast Shapley Games},
  journal      = {arxiv},
  year         = {2026},
  url          = {https://doi.org/10.1016/j.tcs.2013.02.031},
  }

\end{document}